\documentclass[11pt]{amsart}
\usepackage[a4paper,hmargin=1.0in,vmargin=0.97in]{geometry}
\usepackage{amsmath,amssymb,amsthm,booktabs}
\usepackage[hidelinks]{hyperref}
\hypersetup{pdfauthor={Ailian Chen},pdftitle={Quantum Perfect Matchings: From Planar Structure to Undecidability},pdfkeywords={quantum perfect matching, graph genus, undecidability}}
\allowdisplaybreaks[2]
\numberwithin{equation}{section}
\newtheorem{theorem}{Theorem}[section]
\newtheorem{lemma}[theorem]{Lemma}
\newtheorem{proposition}[theorem]{Proposition}
\newtheorem{corollary}[theorem]{Corollary}
\theoremstyle{definition}
\newtheorem{definition}[theorem]{Definition}
\theoremstyle{remark}

\newcommand{\rk}{\operatorname{rank}}
\newcommand{\Tr}{\operatorname{Tr}}
\newcommand{\ReTr}{\operatorname{Re}\Tr}
\newcommand{\defi}{\operatorname{def}}
\newcommand{\eg}{\operatorname{eg}}
\newcommand{\conv}{\operatorname{conv}}
\newcommand{\mad}{\operatorname{mad}}

\newcommand{\Q}{\mathbb Q}
\newcommand{\C}{\mathbb C}
\newcommand{\MP}{\mathcal M}
\newcommand{\RV}{\mathcal R}
\newcommand{\qpm}{\mathrm{QPM}}
\newcommand{\norm}[1]{\lVert #1\rVert_2}
\title[Quantum perfect matchings]{Quantum Perfect Matchings: From Planar Structure to Undecidability}
\date{}
\author{Ailian Chen}
\thanks{School of Mathematics and Statistics, Fuzhou University, Fuzhou, Fujian Province 350108, China. Corresponding author: Ailian Chen, \texttt{elian1425@fzu.edu.cn}.}
\begin{document}
\begin{abstract}
An odd-set inequality shows that, for a planar graph, the normalized rank vectors of finite-dimensional projective packings of its line graph are exactly the rational points of its matching polytope. For an arbitrary graph, the projective packing number of its line graph is at most the matching number plus half the maximum number of vertex-disjoint nonplanar subgraphs. This yields sharp bounds on the matching deficiency of graphs with quantum perfect matchings in terms of orientable and Euler genus. In particular, planar graphs and even-order toroidal graphs have quantum perfect matchings exactly when they have perfect matchings.

We prove that deciding the existence of a quantum perfect matching is undecidable, even for connected cubic graphs, answering a question of Cui, Man\v{c}inska, Nezhadi and Roberson. For fixed $k\ge2$ and $\varepsilon>0$, undecidability persists on even-order graphs of vertex connectivity $k$, maximum degree $k+1$ and maximum average degree at most $k+\varepsilon$. In contrast, every even-order $k$-connected graph of maximum degree at most $k$ has a perfect matching. The reduction from quantum $3$-colorability uses equality cases of trace inequalities on subgraphs of $K_7$ and rules out any computable upper bound, in terms of graph order, on the required Hilbert space dimension.
\end{abstract}
\maketitle
\enlargethispage{3pt}

\section{Introduction}

Quantum perfect matchings were introduced by Cui, Man\v{c}inska, Nezhadi and Roberson~\cite{QPM} via a nonlocal game for perfect matchings. A perfect classical strategy exists precisely when the graph has a perfect matching. They showed that the bipartite $L$-perfect matching game admits a perfect quantum strategy only if it admits a perfect classical strategy. In the general perfect matching game, $K_7$ has a quantum perfect matching, whereas $K_5$ does not. They established undecidability of quantum perfect matching for hypergraphs, leaving the graph case open. They also asked for a combinatorial characterization of quantum perfect matching~\cite[Section 1.2]{QPM}, motivated by the characterization of quantum isomorphism in the commuting operator model via homomorphism counts from planar graphs~\cite{MRIsom}.

Man\v{c}inska, Roberson and Varvitsiotis~\cite{MRV} related the existence of perfect entangled strategies to independent set games. Undecidability for nonlocal games was established in work of Slofstra~\cite{Slofstra} and Ji, Natarajan, Vidick, Wright and Yuen~\cite{MIPRE}. Harris~\cite[Corollary 4.13]{Harris} proved undecidability of exact finite-dimensional quantum $3$-colorability. His later work on approximate quantum $3$-coloring~\cite{HarrisApprox} establishes undecidability of the gapped promise problem. Arkhipov's theorem~\cite{Arkhipov} implies that on connected planar graphs a graph incidence game has a perfect quantum strategy only if it has a perfect classical strategy; see also Paddock, Russo, Silverthorne and Slofstra~\cite{PRSS}. Those games impose parity constraints on involutions, whereas quantum perfect matching requires a partition of the identity at every vertex.

We adapt Arkhipov's contraction argument to estimate the ranks of the projections on an odd edge cut and of the complementary projections at the vertices of the odd set. This yields an odd-set inequality, a description of all normalized rank vectors on planar graphs, and sharp bounds in terms of genus. For undecidability we use the Kochen--Specker set with seven contexts on $K_7$~\cite{KS,QPM}. We derive rank and compression identities for every quantum perfect matching of $K_7$ and trace inequalities for $K_7$ with one or two edges deleted. The equality cases give the projection identities needed to reduce quantum $3$-colorability to quantum perfect matching.

All graphs are finite, undirected and simple unless stated otherwise (see~\cite{Diestel} for standard graph terminology). For $G=(V,E)$ write $L(G)$ for its line graph, $\nu(G)$ for the matching number, and $\defi(G)=|V|-2\nu(G)$ for its matching deficiency. For $U\subseteq V$, let $E(U)=E(G[U])$ and let $\delta(U)$ be the set of edges with exactly one endpoint in $U$, with $\delta(v)=\delta(\{v\})$.

A finite-dimensional projective packing of $L(G)$ is a family $(P_e:e\in E)$ of orthogonal projections on $\C^d$, for some positive integer $d$, such that
\begin{equation}\label{eq:pack}
 P_eP_f=0\quad\text{whenever $e\ne f$ and $e,f$ share an endpoint.}
\end{equation}
The characterization by projections~\cite[Lemma 6.1 and Theorem 6.2]{QPM} states that $G$ has a quantum perfect matching if and only if there are projections satisfying
\begin{equation}\label{eq:qpm}
 \sum_{e\in\delta(v)}P_e=I\qquad(v\in V).
\end{equation}
The projections in each such sum are automatically pairwise orthogonal, so \eqref{eq:pack} follows. Write $\qpm(G)$ if these equations have a solution in positive finite dimension. We consider exact finite-dimensional solutions, not limiting or commuting operator strategies.

Equivalently, $\qpm(G)$ holds if and only if the universal unital $C^*$-algebra generated by the edge projections subject to \eqref{eq:qpm} (possibly the zero algebra) has a unital representation on a nonzero finite-dimensional Hilbert space. Fritz studied free hypergraph $C^*$-algebras defined by such partitions of unity~\cite{Fritz}, including undecidable questions about their representations. Here each edge projection occurs in the relations for its two endpoints. We prove undecidability under this restriction.

Let $\RV(G)$ be the set of normalized rank vectors $x_e=d^{-1}\rk P_e$ of all finite-dimensional projective packings of $L(G)$, and let
\[
 \alpha_p(L(G))=\sup_{x\in\RV(G)}\sum_{e\in E}x_e,
 \qquad
 \MP(G)=\conv\{\mathbf 1_M:M\text{ is a matching of }G\}.
\]
Write $x(A)=\sum_{e\in A}x_e$ for a set of edges $A$. For projective packings, see~\cite[Section 2.3]{QPM} and~\cite{Roberson}. Tracial polynomial optimization of quantum graph parameters is studied in~\cite{GDL}. In Edmonds's description of the matching polytope~\cite{Edmonds}, nonnegativity and the degree constraints hold automatically for normalized projection ranks; it remains to check the odd-set inequalities.

The quantum independence number $\alpha_q(J)$ is the largest integer $t$ for which there are projections $P_{i,v}$, $i\in\{1,\ldots,t\}$, $v\in V(J)$, on a nonzero finite-dimensional Hilbert space, with $\sum_{v\in V(J)}P_{i,v}=I$ for each $i$, and $P_{i,v}P_{j,w}=0$ if $i\ne j$ and either $v=w$ or $vw\in E(J)$~\cite{MRHom}; see also~\cite[Definition 2.26]{QPM}.
\begin{theorem}[Odd-set inequality]\label{thm:odd}
Let $x\in\RV(G)$ and let $U\subseteq V$ have odd cardinality. If $F\subseteq E(U)$ and $G[U]-F$ is planar, then
\begin{equation}\label{eq:odd}
 x(E(U))\le \frac{|U|-1}{2}+\sum_{e\in F}\min\{x_e,1-x_e\},
\end{equation}
In particular, if $G[U]$ is planar,
\begin{equation}\label{eq:planarodd}
 x(E(U))\le \frac{|U|-1}{2}.
\end{equation}
The coefficient of the sum in \eqref{eq:odd} is best possible, even when $|F|=1$.
\end{theorem}

\begin{theorem}[Planar matching polytope]\label{thm:polytope}
If $G$ is planar, then
\begin{equation}\label{eq:polytope}
 \RV(G)=\MP(G)\cap\Q^E.
\end{equation}
Consequently, for every real edge-weight vector $w$,
\[
 \max_{x\in\RV(G)} w^\mathsf{T}x
   =\max_{M\text{ matching}}\sum_{e\in M}w_e.
\]
\end{theorem}

Let $p(G)$ be the maximum number of pairwise vertex-disjoint nonplanar subgraphs of $G$, and let $g(G)$ and $\eg(G)$ be the orientable genus and Euler genus, respectively; see~\cite{MoharThomassen} for graph embeddings in surfaces. The Euler genus is the minimum of $2-\chi(\Sigma)$ over closed connected surfaces $\Sigma$ in which $G$ embeds. Let $a_v(G)$ and $a_e(G)$ denote the minimum numbers of vertices and edges, respectively, whose deletion makes $G$ planar. We have
\begin{equation}\label{eq:topological}
 p(G)\le \min\{g(G),\eg(G),a_v(G),a_e(G)\}.
\end{equation}

Let $q(J)$ count the odd components of a graph $J$, and let $q_{\rm np}(J)$ count its nonplanar odd components.

\begin{theorem}[Genus bound]\label{thm:genus}
For every graph $G$ and every $S\subseteq V(G)$ such that $q(G-S)-|S|=\defi(G)$,
\begin{equation}\label{eq:genus}
 0\le \alpha_p(L(G))-\nu(G)\le \frac{q_{\rm np}(G-S)}{2}\le \frac{p(G)}{2}.
\end{equation}
In particular, if $G$ has a quantum perfect matching, then
\begin{equation}\label{eq:def}
 \defi(G)\le p(G)\le\min\{g(G),\eg(G),a_v(G),a_e(G)\}.
\end{equation}
Moreover, the quantum independence number satisfies
\begin{equation}\label{eq:alphaq}
 0\le\alpha_q(L(G))-\nu(G)\le\left\lfloor\frac{p(G)}2\right\rfloor.
\end{equation}
\end{theorem}

\begin{corollary}\label{cor:surface}
If $G$ is planar, then it has a quantum perfect matching if and only if it has a perfect matching. The same holds for any even-order graph embeddable in the torus or projective plane. For every graph embeddable in either of those surfaces,
\[
       \alpha_q(L(G))=\nu(G).
\]
\end{corollary}

\begin{theorem}[Sharpness]\label{thm:sharp}
For every integer $h\ge1$, there is a simple $2$-connected graph $G_h$ of maximum degree three with a four-dimensional quantum perfect matching such that
\[
 \defi(G_h)=p(G_h)=g(G_h)=\eg(G_h)=a_v(G_h)=a_e(G_h)=h.
\]
In particular, the bound in \eqref{eq:genus} is sharp even in this graph class. The bound in \eqref{eq:alphaq} is also sharp.
\end{theorem}

\begin{theorem}[Structure at equality]\label{thm:saturation}
Let $G$ have Gallai--Edmonds decomposition $(D,A,C)$ and suppose that $h=\defi(G)\ge1$ and $p(G)\le h$. Then $\qpm(G)$ holds if and only if the following conditions hold:
\begin{enumerate}
\item exactly $h$ components of $G[D]$ are nonplanar;
\item each of these nonplanar components has a quantum perfect matching;
\item the bipartite graph between $A$ and the remaining (planar) components of $G[D]$, with adjacency given by the existence of an edge of $G$, has a perfect matching.
\end{enumerate}
In particular, if $\defi(G)=g(G)=h$ and $\qpm(G)$ holds, then each of the $h$ nonplanar components has orientable genus one.
\end{theorem}

\begin{corollary}\label{cor:g2}
Decidability of $\qpm$ on even-order graphs of orientable genus at most two is equivalent to decidability on odd-order graphs of orientable genus at most one, and to decidability on nonplanar factor-critical graphs of orientable genus one.
\end{corollary}

\begin{theorem}[Undecidability]\label{thm:main}
The problem of deciding whether $\qpm(G)$ holds is undecidable on each of the following graph classes:
\begin{enumerate}
\item connected simple $6$-regular graphs whose Gallai--Edmonds decomposition $(D,A,C)$ satisfies $C=\varnothing$, $A$ independent, and each component of $G[D]$ is isomorphic to $K_7-e$;
\item connected simple cubic graphs.
\end{enumerate}
For graphs of maximum degree at most two, $\qpm(G)$ is equivalent to the existence of a perfect matching.
\end{theorem}

Define the maximum average degree by
\[
 \mad(G)=\max_{\varnothing\ne J\subseteq G}\frac{2|E(J)|}{|V(J)|}.
\]

\begin{theorem}[Sharp connectivity and density thresholds]\label{thm:threshold}
Fix an integer $k\ge2$. Every even-order $k$-connected graph of maximum degree at most $k$ has a perfect matching. The same conclusion holds if the maximum-degree assumption is replaced by $\mad(G)\le k$. For any fixed $\varepsilon>0$, deciding $\qpm(G)$ is undecidable even for even-order graphs satisfying
\[
 \kappa(G)=k,\qquad \Delta(G)=k+1,\qquad \mad(G)\le k+\varepsilon,
\]
where $\kappa(G)$ and $\Delta(G)$ denote vertex connectivity and maximum degree, respectively.
When $k=2$, one may in addition require the girth to exceed any prescribed constant.
\end{theorem}

The existence of a perfect matching in the first two cases follows from Tutte's theorem.

Cui et al.~\cite[Theorem 6.2]{QPM} proved that $\qpm(G)$ holds if and only if $\alpha_q(2L(G))=|V(G)|$, where $2L(G)$ denotes the disjoint union of two copies of $L(G)$. Theorem~\ref{thm:genus} bounds $\alpha_q(L(G))$ in terms of the matching number and genus, whereas Corollary~\ref{cor:line} below proves its noncomputability even on connected $4$-regular line graphs.

Corollaries~\ref{cor:dimension} and~\ref{cor:RE} also rule out a characterization of the form
\[
  \qpm(G)\ \Longleftrightarrow\ R(G,H)\text{ holds for every }H\in\mathcal H,
\]
where $\mathcal H$ is a computably enumerable family of finite objects and $R$ is uniformly decidable. Enumerating $\mathcal H$ would semidecide the failure of the right-hand side; enumerating dimensions semidecides $\qpm(G)$. Thus no analogue of the planar homomorphism-count characterization of this form exists for finite-dimensional quantum perfect matching.

Sections~\ref{sec:odd}--\ref{sec:sharp} establish the odd-set inequality, its consequences, and sharpness. Sections~\ref{sec:local}--\ref{sec:cubic} prove the trace inequalities and the reductions. Sections~\ref{sec:threshold} and~\ref{sec:conseq} give the degree and connectivity thresholds and the consequences for computability.

\section{The planar odd-set inequality}\label{sec:odd}

For a projective packing satisfying \eqref{eq:pack}, let
\[
 r_e=\rk P_e,\qquad D_v=I-\sum_{e\in\delta(v)}P_e,
 \qquad s_v=\rk D_v.
\]
At each vertex, $D_v$ and the incident edge projections are mutually orthogonal and sum to $I$. Taking ranks gives
\begin{equation}\label{eq:rankidentity}
 2\sum_{e\in E(U)}r_e+
 \sum_{e\in\delta(U)}r_e+\sum_{v\in U}s_v
   =|U|d
\end{equation}
for every $U\subseteq V$.

\begin{lemma}[Rank inequality]\label{lem:rank}
Let $U$ have odd cardinality and $F\subseteq E(U)$. If $G[U]-F$ is planar, then
\begin{equation}\label{eq:rank}
 d\le
 \sum_{e\in\delta(U)}r_e+
 \sum_{v\in U}s_v+
 2\sum_{e\in F}\min\{r_e,d-r_e\}.
\end{equation}
\end{lemma}

\begin{proof}
For each edge $e$ put $A_e=I-2P_e$ and for each vertex $v$ put $B_v=I-2D_v$. These matrices are self-adjoint involutions. The matrices at a given vertex commute, and
\begin{equation}\label{eq:parity}
 B_v\prod_{e\in\delta(v)} A_e=-I.
\end{equation}
Indeed, on each of the orthogonal summands of the associated partition of the identity, exactly one factor acts as $-I$ and the remaining factors as $I$.

Consider the components of the planar graph $G[U]-F$ separately, embedding each in an oriented sphere. Retain a label $A_e$ at the endpoint in $U$ of every edge $e\in\delta(U)$, two labels $A_e$ for every edge $e\in F$ (one at each endpoint), and a label $B_v$ at each $v\in U$. Insert the additional labels anywhere in the cyclic order at their vertices. Initially all labels at a vertex commute, so their cyclic order is immaterial for \eqref{eq:parity}.

Choose a spanning tree in each component and contract its edges one at a time, keeping the cyclic order induced by the embedding. The product of the labels in cyclic order at each vertex remains $I$ or $-I$. Indeed, suppose an edge with label $A$ joins two distinct vertices to be identified by contraction. Cyclically rotate the two products to write
\[
     AU=\epsilon I,\qquad AV=\eta I
     \qquad(\epsilon,\eta\in\{1,-1\}).
\]
Cyclic rotation conjugates the product by invertible factors and hence preserves a scalar matrix, even without commutativity. Since $A^2=I$, we have $U=\epsilon A$ and $V=\eta A$, hence
\[
                       UV=\epsilon\eta I.
\]
Up to cyclic rotation, this is the product in the induced cyclic order at the contracted vertex. Equivalently, glue the two oriented vertex disks along a thin band representing the contracted tree edge; the boundary of the merged disk traverses the two former boundary words with their two occurrences of $A$ removed. No commutation of labels at different vertices is used.

After contracting the tree, take a small disk around the resulting vertex. All non-tree edges are disjoint arcs in the complementary disk, pairing their two occurrences in the cyclic word. The pairings are therefore noncrossing. Including the additional labels, the product $W_C$ for a component $C$ is $(-1)^{|V(C)|}I$. For an isolated vertex the same assertion follows directly from \eqref{eq:parity}.

Concatenate the words for the components, starting at any position in each cyclic word, to form $W$. Because $|U|$ is odd, $W=-I$. Construct a new word $W'$ by replacing the labels for $e\in\delta(U)$ and all $B_v$ by $I$, and replacing both labels for each $e\in F$ by the same scalar matrix $\sigma_e I$, where $\sigma_e\in\{1,-1\}$.

The product of the scalar signs introduced for edges of $F$ is $1$, including when their endpoints lie in different components. After removing the scalar factors, cancel the remaining non-tree edge labels in pairs. Indeed, a noncrossing pairing of finitely many occurrences in a disk has a pair of consecutive occurrences, and deleting the pair preserves noncrossing. The two labels are the same involution, so their product is $I$. This proves $W'=I$.

For square matrices $M_i,N_i$ of the same size, telescoping and subadditivity of rank give
\[
    \rk(M_1\cdots M_t-N_1\cdots N_t)
       \le\sum_{i=1}^{t}\rk(M_i-N_i).
\]
Apply this to $W,W'$. The rank of $W-W'$ is $d$; the contribution of an edge of the cut is $r_e$, and that of $B_v$ is $s_v$. For $e\in F$, choose $\sigma_e$ to minimize the rank difference. We have
\[
 \min_{\sigma\in\{1,-1\}}\rk(A_e-\sigma I)=\min\{r_e,d-r_e\}.
\]
Each such label occurs twice. Summing the contributions proves \eqref{eq:rank}.
\end{proof}

\begin{proof}[Proof of Theorem~\ref{thm:odd}]
Substitution of \eqref{eq:rankidentity} into \eqref{eq:rank} and division by $2d$ give \eqref{eq:odd}. Taking $F=\varnothing$ proves \eqref{eq:planarodd}. Sharpness is established in Section~\ref{sec:sharp}.
\end{proof}

For a quantum perfect matching, all $D_v$ vanish. In this case Lemma~\ref{lem:rank} with $F=\varnothing$ gives the odd-cut inequality
\begin{equation}\label{eq:cut}
 \sum_{e\in\delta(U)}\rk P_e\ge d
 \quad\text{whenever $|U|$ is odd and $G[U]$ is planar.}
\end{equation}
The contraction argument is due to Arkhipov~\cite[Theorem 22]{Arkhipov}; the additional labels allow the rank comparison.

\section{The matching polytope on planar graphs}\label{sec:structure}

\begin{proof}[Proof of Theorem~\ref{thm:polytope}]
Every normalized rank vector satisfies
\[
         x_e\ge0\quad(e\in E),\qquad
         x(\delta(v))\le1\quad(v\in V)
\]
by \eqref{eq:pack}. Every induced subgraph of a planar graph is planar, so Theorem~\ref{thm:odd} gives all odd-set inequalities \eqref{eq:planarodd}. Edmonds's matching polytope theorem~\cite{Edmonds} states that these inequalities describe $\MP(G)$. As normalized ranks are rational, this proves the inclusion $\RV(G)\subseteq\MP(G)\cap\Q^E$.

For the converse, which holds for any graph, let $x\in\MP(G)\cap\Q^E$. Write $x=\sum_{i=1}^{t}\lambda_i\mathbf 1_{M_i}$, where $M_i$ are matchings, $\lambda_i\ge0$ and $\sum_i\lambda_i=1$. The coefficients may be chosen rational: the feasible set of coefficients is a nonempty bounded polyhedron defined by rational equalities and inequalities, and has a rational extreme point. Choose a common denominator $d$ for these coefficients. On a $d$-dimensional space take an orthogonal direct sum of $d\lambda_i$ copies of the one-dimensional projective packing given by $M_i$, for each $i$. The resulting edge projections obey \eqref{eq:pack}, with normalized rank vector exactly $x$.

The assertion for edge weights follows because a linear function on $\MP(G)$ has a maximizing matching incidence vector, which belongs to $\RV(G)$ in dimension one.
\end{proof}

In particular, the projective packing number of the line graph of a planar graph equals its matching number. The construction does not show that a prescribed denominator of $x$ suffices as the dimension.

\section{Packing bounds and graph genus}

\begin{lemma}\label{lem:top}
Inequality \eqref{eq:topological} holds for every graph.
\end{lemma}

\begin{proof}
Any vertex set whose deletion makes $G$ planar must meet each member of a family of pairwise vertex-disjoint nonplanar subgraphs. Similarly, any set of edges whose deletion makes the graph planar must contain an edge of each subgraph. This proves both deletion bounds.

For the genus bounds, embed $G$ in a closed connected surface $\Sigma$ and choose $k$ pairwise vertex-disjoint nonplanar subgraphs. By choosing a nonplanar component of each, we may assume they are connected. Choose pairwise disjoint connected regular neighborhoods $N_1,\ldots,N_k$ of these subgraphs, small enough to have nonempty boundary. Let $M_1,\ldots,M_\ell$ be the closures of the components of the complement of their union. Let $b$ be the total number of their common boundary circles. Attach a disk to each boundary circle of each piece and denote the resulting Euler genera by $u_i$ and $w_j$, respectively. Euler characteristic is additive when gluing along circles, so
\[
 2-\chi(\Sigma)=
 \sum_{i=1}^k u_i+\sum_{j=1}^{\ell}w_j
             +2(b-k-\ell+1).
\]
The adjacency multigraph of the pieces along their boundary circles is connected; hence $b\ge k+\ell-1$. Each $u_i\ge1$, since capping a genus-zero neighborhood would embed the corresponding nonplanar subgraph in a sphere. Thus $2-\chi(\Sigma)\ge k$. If $\Sigma$ is orientable, then all the capped neighborhoods are orientable and $u_i\ge2$, so the orientable genus of $\Sigma$ is at least $k$. Minimizing over embeddings proves both genus bounds.
\end{proof}

\begin{proof}[Proof of Theorem~\ref{thm:genus}]
Fix a projective packing with rank vector $x$, and write $z_v=s_v/d=1-x(\delta(v))$. By \eqref{eq:rankidentity} with $U=V$,
\begin{equation}\label{eq:slack}
 z(V)=|V|-2x(E),\qquad z_v\ge0,
\end{equation}
where $z(A)=\sum_{v\in A}z_v$ for a vertex set $A$.

Fix $S\subseteq V$. For the vertex set $D$ of each planar odd component, Lemma~\ref{lem:rank} with $F=\varnothing$ gives
\[
              1\le x(\delta(D))+z(D).
\]
Let $U_S$ be the union of the vertex sets of the planar odd components of $G-S$. There are no edges between distinct components of $G-S$; all edges of their cuts meet $S$. The sets $D$ are disjoint, so
\[
 q(G-S)-q_{\rm np}(G-S)
   \le \sum_{v\in S}x(\delta(v))+z(U_S)
   =|S|-z(S)+z(U_S).
\]
In particular,
\begin{equation}\label{eq:tutte}
 q(G-S)-|S|\le q_{\rm np}(G-S)+z(V).
\end{equation}
The Tutte--Berge formula~\cite{LP} states that
\[
 \defi(G)=\max_{S\subseteq V}\bigl(q(G-S)-|S|\bigr).
\]
For any maximizing set $S$, equations \eqref{eq:slack} and \eqref{eq:tutte} yield
\[
 |V|-2\nu(G)\le q_{\rm np}(G-S)+|V|-2x(E).
\]
Thus $x(E)\le \nu(G)+q_{\rm np}(G-S)/2$. Taking the supremum over projective packings proves the first upper bound in \eqref{eq:genus}. The second follows since the nonplanar odd components of $G-S$ are pairwise vertex-disjoint. The lower bound follows from one-dimensional projective packings given by matchings.

If $G$ has a quantum perfect matching, the corresponding projective packing has value $|V|/2$, giving \eqref{eq:def}. Finally, for every graph $J$ one has $\alpha(J)\le\alpha_q(J)\le\alpha_p(J)$; the latter inequality follows by summing the projections over the independent set labels (see~\cite[Section 2.3]{QPM} and~\cite{Roberson}). Since $\alpha(L(G))=\nu(G)$ and $\alpha_q$ is integer-valued, \eqref{eq:alphaq} follows.
\end{proof}

\begin{proof}[Proof of Corollary~\ref{cor:surface}]
For planar graphs $p(G)=0$. For a graph embeddable in the torus or projective plane, Lemma~\ref{lem:top} gives $p(G)\le1$. If $|V|$ is even, the nonnegative integer $\defi(G)$ is even; hence \eqref{eq:def} implies $\defi(G)=0$ whenever a quantum perfect matching exists. A perfect matching gives a one-dimensional solution of \eqref{eq:qpm}. The equality for the quantum independence number follows from \eqref{eq:alphaq}.
\end{proof}

\begin{proof}[Proof of Theorem~\ref{thm:saturation}]
The Gallai--Edmonds theorem~\cite{LP} states that $G[D]$ has $|A|+h$ factor-critical components, that $G[C]$ has a perfect matching, and that there are no edges from $D$ to $C$. Here $D$ is the set of vertices left unmatched by at least one maximum matching, $A=N(D)\setminus D$ and $C=V\setminus(D\cup A)$.

Suppose $G$ has a quantum perfect matching in dimension $d$. Let $t$ be the number of nonplanar components of $G[D]$. Since they are vertex-disjoint, $t\le p(G)\le h$. Each of the $|A|+h-t$ planar components is odd and has normalized rank at least one on its cut to $A$ by \eqref{eq:cut}. On the other hand, the total normalized rank incident to vertices of $A$ is $|A|$. Therefore
\[
 |A|+h-t
 \le \sum_{\substack{B\text{ a planar}\text{component of }G[D]}}x(\delta(B))
 \le |A|.
\]
It follows that $t=h$ and both inequalities are equalities. Each planar component has cut rank exactly $d$. All projections on edges from $A$ to nonplanar components are zero, as are those on edges within $A$ or from $A$ to $C$. In particular the restrictions to the nonplanar components satisfy all their vertex equations.

The normalized ranks on edges from $A$ to planar components give weights on the edges of the bipartite graph in (3) by summing the ranks over all edges between a given vertex and component. The edge weights sum to one at each vertex; Hall's theorem gives a perfect matching. This proves necessity.

Conversely, using the matching in (3), take one edge from each vertex of $A$ to its assigned planar component. Factor-criticality permits these edges to be completed to a classical perfect matching on the union of $A$ and the planar components. Include a perfect matching of $G[C]$. The remaining components have quantum perfect matchings by (2). Take sufficiently many direct sums of each solution to obtain a common dimension; use $I$ on the classical matching edges and zero on all unused edges. This is a quantum perfect matching of $G$.

Finally, if $g(G)=h$, the disjoint regular neighborhoods of the $h$ nonplanar components in a minimum-genus orientable embedding each have positive genus. Their genera sum to at most $h$ by Lemma~\ref{lem:top}; hence each has genus one.
\end{proof}

\begin{proof}[Proof of Corollary~\ref{cor:g2}]
For an odd-order graph of genus at most one, \eqref{eq:def} implies that a quantum perfect matching can exist only at deficiency one. Theorem~\ref{thm:saturation} (with $h=1$) reduces the decision problem to that on the unique nonplanar toroidal factor-critical component, together with a classical bipartite matching test. The genus-zero case is excluded by odd order and Corollary~\ref{cor:surface}. An analogous argument for even order and genus at most two accepts graphs of deficiency zero, excludes graphs of deficiency greater than two, and reduces the case of deficiency two to testing two nonplanar toroidal factor-critical components, using Theorem~\ref{thm:saturation}.

For the converse, given a nonplanar toroidal factor-critical graph $J$, take two disjoint copies of $J$, add a vertex $z$ adjacent to a new leaf $w$, and join $z$ to one vertex in each copy. The resulting connected graph has even order and orientable genus at most two: the copies can be joined by bridges in the connected sum of two tori. In any quantum perfect matching the projection on $zw$ equals $I$, so both edges from $z$ to the copies have projection zero. The resulting graph has a quantum perfect matching exactly when $J$ does, by restriction and by using the same solution on both copies. This proves the converse reduction.
\end{proof}

\section{Sharpness with bounded degree}\label{sec:sharp}

The known quantum perfect matching of the toroidal graph $K_7$~\cite[Lemma 6.4]{QPM} gives equality in the orientable genus bound. We construct $2$-connected examples of maximum degree three with four-dimensional quantum perfect matchings.

\begin{lemma}\label{lem:lobe}
There is a simple $2$-connected graph $H$ on $19$ vertices and maximum degree three, such that $H$ has a four-dimensional quantum perfect matching,
\[
             g(H)=\eg(H)=a_v(H)=a_e(H)=1.
\]
\end{lemma}
\begin{proof}
Take the complete bipartite graph $K_{3,3}$, with rows $r_i$ and columns $c_j$ ($1\le i,j\le3$). Replace each vertex by a triangle, joining its three former incident edges to three different triangle vertices. Subdivide the connecting edge corresponding to $r_1c_1$ once. Denote the resulting graph by $H$.

This graph has $6\cdot3+1=19$ vertices and maximum degree three. It is $2$-connected: deleting a triangle vertex leaves the other two vertices of that triangle adjacent, and the triangles corresponding to the other five original vertices remain connected because $K_{3,3}$ minus a vertex is connected. The two surviving vertices of the triangle have edges to this connected subgraph, and the subdivision vertex, if present, still has a neighbor. Deleting the subdivision vertex instead leaves a connected graph because $K_{3,3}-r_1c_1$ is connected.

To construct the projections, use the Pauli matrices
\[
 X=\begin{pmatrix}0&1\\1&0\end{pmatrix},\quad
 Y=\begin{pmatrix}0&-\mathrm i\\\mathrm i&0\end{pmatrix},\quad
 Z=\begin{pmatrix}1&0\\0&-1\end{pmatrix}.
\]
With $I_2$ the $2\times2$ identity matrix, consider the Mermin--Peres magic square~\cite{Mermin,Peres}
\[
 \begin{pmatrix}
 X\otimes I_2&I_2\otimes X&X\otimes X\\
 I_2\otimes Z&Z\otimes I_2&Z\otimes Z\\
 X\otimes Z&Z\otimes X&Y\otimes Y
 \end{pmatrix}.
\]
The three entries in each row or column are commuting self-adjoint involutions. Each row product and the first two column products equal $I_4$, while the last column product is $-I_4$. This follows directly from $X^2=Y^2=Z^2=I_2$, $XZ=-\mathrm iY$ and $ZX=\mathrm iY$.

Negate the entries in positions $(2,1)$ and $(3,2)$. The products at the six vertices are now $-I_4$ except at $r_1$, where the product is $I_4$. Label an unsubdivided connecting edge by the resulting entry. On the subdivided edge $r_1c_1$, use the negative of that entry on the edge incident with the triangle of $r_1$ and the entry itself on the other edge. Then every triangle has three commuting external involutions with product $-I_4$, and the two involutions meeting at the subdivision vertex are opposite.

Convert each external involution $A$ to the projection $(I_4-A)/2$. At a triangle let its three external projections be $P_1,P_2,P_3$. They commute; on each common eigenspace exactly one or all three of the projections act as the identity, since the product of their associated involutions is $-I_4$. Assign the internal edge opposite vertex $i$ the projection
\[
             R_i=P_i(I_4-P_j)(I_4-P_k),
             \qquad\{i,j,k\}=\{1,2,3\}.
\]
On each joint eigenspace the projection identity at vertex $i$ is $P_i+R_j+R_k=I_4$, with the three terms orthogonal. At the subdivision vertex the two projections are complementary. This proves \eqref{eq:qpm} on $H$.

Finally, $K_{3,3}$ embeds in both the torus and the projective plane. For the torus one may take the rotation system of $K_{3,3}$ in which the neighbors at all six vertices are in increasing cyclic order: the three facial walks have length six, giving Euler characteristic zero. For the projective plane, place a six-cycle on the boundary of a M\"obius band and draw the three remaining edges as disjoint transverse fibers joining opposite boundary points, then cap the boundary. Replacing vertices by small triangles inside vertex disks and subdividing an edge preserve both embeddings. Conversely $H$ contains $K_{3,3}$ as a minor, so is nonplanar. Hence $g(H)=\eg(H)=1$.

Deleting any unsubdivided connecting edge makes $H$ planar: the corresponding $K_{3,3}$ minus one edge is planar, and replacing vertices by triangles and subdividing an edge can be carried out within a planar embedding. Deleting one of its endpoints also suffices. Since $H$ is nonplanar, both deletion minima equal one.
\end{proof}

For sharpness of the coefficient in Theorem~\ref{thm:odd}, take $U=V(H)$ and $F=\{f\}$, where $f$ is any unsubdivided connecting edge. Its involution is traceless, so $x_f=1/2$. As $H-f$ is planar and $H$ has a quantum perfect matching, we have $x(E(H))=19/2=9+\min\{x_f,1-x_f\}$.

\begin{proof}[Proof of Theorem~\ref{thm:sharp}]
In the graph $H$ from Lemma~\ref{lem:lobe}, subdivide one edge twice to obtain a graph $H'$. The two new vertices $u,v$ are distinct adjacent vertices of degree two. If the projection on the subdivided edge was $P$, assign $P,I_4-P,P$ along the new three-edge path. This preserves the equations at its endpoints and at the two new vertices. Thus $H'$ has order $21$, is $2$-connected and subcubic, and has a four-dimensional quantum perfect matching. Subdivision preserves the orientable and Euler genera. Choose the subdivided edge different from a fixed unsubdivided planarizing connecting edge $f$ of $H$, so $H'-f$ is planar and $u,v$ remain adjacent.

Take $h$ disjoint copies $H'_1,\ldots,H'_h$, with corresponding vertices $u_i,v_i$. Add a cycle with successive vertices
\[
 x_1,y_1,x_2,y_2,\ldots,x_{2h},y_{2h}
\]
and add the edges $x_{2i-1}u_i$, $x_{2i}v_i$ for each $1\le i\le h$. This defines $G_h$. The construction produces a simple graph. Each copy is joined to the cycle at two distinct vertices of the cycle and two distinct vertices in the copy. Deleting any one vertex leaves the cycle or its remaining path connected, and each remaining copy is connected and remains adjacent to the cycle or its remaining path. Thus $G_h$ is $2$-connected. All degrees are at most three.

Use the four-dimensional quantum perfect matching inside each copy. On the cycle assign $I_4$ to every $x_jy_j$ and zero to its remaining edges. Assign zero to all the edges linking copies to the cycle. This defines a quantum perfect matching on $G_h$.

The $h$ copies are vertex-disjoint nonplanar subgraphs. The graph $G_h$ embeds in both an orientable surface of genus $h$ and a nonorientable surface of genus $h$. In either of the genus-one embeddings of a copy, the adjacent vertices $u_i,v_i$ lie on a common face. A small disk in that face can be chosen with two disjoint arcs from $u_i,v_i$ to its boundary. Removing the open disk gives a punctured torus or punctured projective plane with two marked points on its boundary. Draw the cycle on a sphere and choose $h$ disjoint disks adjacent to the pairwise disjoint paths $x_{2i-1}y_{2i-1}x_{2i}$, using two disjoint short arcs from the endpoints of each path to its disk boundary. Replace each disk with the appropriate punctured surface, identifying the marked points with the ends of those arcs. The added edges are thus embedded without crossings. The resulting connected sums have the asserted genera.

It follows from Lemma~\ref{lem:top} that
\[
                 h\le p(G_h)\le\min\{g(G_h),\eg(G_h)\}\le h.
\]
Similarly, deleting the edge corresponding to $f$ in each copy permits the same attachments in planar disks, since the two attachment vertices are still adjacent. Thus $a_e(G_h)\le h$. Deleting one endpoint of each of these edges also yields a planar subgraph, giving $a_v(G_h)\le h$. Lemma~\ref{lem:top} proves equality for both.

Deleting $S=\{x_1,\ldots,x_{2h}\}$ leaves the $h$ odd copies and the $2h$ isolated vertices $y_j$. Therefore
\[
          q(G_h-S)-|S|=3h-2h=h.
\]
The Tutte--Berge formula gives $\defi(G_h)\ge h$, while Theorem~\ref{thm:genus} gives the reverse inequality. The difference in \eqref{eq:genus} equals $h/2$: the constructed packing has value $|V(G_h)|/2$ and no packing of a line graph can exceed this value by \eqref{eq:slack}.

The bound on the quantum independence number is also attained. The line graph of $G_h$ contains, as an induced subgraph, the disjoint union of $h$ copies of $L(H')$ and an independent set of $2h$ vertices corresponding to the edges $x_jy_j$. By~\cite[Theorem 6.2]{QPM},
\[
        \alpha_q(2L(H'))=|V(H')|=21,
\]
where $2L(H')$ denotes the disjoint union of two copies. The quantum independence number is superadditive on disjoint unions (use tensor products of independent-set strategies) and cannot decrease when passing to a graph containing it as an induced subgraph (extend the answer projections by zero). Pairing the copies and using a classical maximum matching in the last copy when $h$ is odd, we obtain
\[
 \alpha_q(L(G_h))\ge
  21\left\lfloor\frac h2\right\rfloor+10(h\bmod 2)+2h
  =\nu(G_h)+\left\lfloor\frac h2\right\rfloor.
\]
Here $\nu(H')=10$ follows from its odd order, genus one and quantum perfect matching by Theorem~\ref{thm:genus}. Equality now follows from \eqref{eq:alphaq}.
\end{proof}

\section{Boundary inequalities and their equality cases}\label{sec:local}
All projections in a given argument act on $\C^d$, and $I=I_d$. As in Section~\ref{sec:odd}, set $D_v=I-\sum_{e\in\delta(v)}P_e$. We establish trace inequalities for two spanning subgraphs of $K_7$ and determine their equality cases.

\begin{lemma}\label{lem:cubic}
If the matching number of $H$ is at most two and $S=\sum_{e\in E(H)}P_e$ for a projective packing of $L(H)$, then
\begin{equation}\label{eq:cubic}
\Tr[S(S-I)(S-2I)]=0.
\end{equation}
\end{lemma}
\begin{proof}
In the trace expansion of $S^3$, the trace of a product indexed by three distinct edges vanishes: at least two of the edges are incident, and cyclically permuting the factors makes these two consecutive. The terms with precisely two distinct edges have total trace $3\sum_{e\ne f}\Tr(P_eP_f)$, while those with one edge have total trace $\sum_e\Tr P_e$. The expansion of $\Tr S^2$ gives \eqref{eq:cubic}.
\end{proof}

\begin{lemma}\label{lem:K7}
In any quantum perfect matching of $K_7$, each edge projection has rank $d/6$. For disjoint edges $e,f$,
\begin{equation}\label{eq:angle}
P_eP_fP_e=\tfrac14 P_e,\qquad P_fP_eP_f=\tfrac14 P_f.
\end{equation}
There is a quantum perfect matching of $K_7$ in dimension six with rank-one projections.
\end{lemma}
\begin{proof}
Fix disjoint edges $e,g$. Multiply the vertex equations at the other three vertices on the left by $P_e$ and on the right by $P_g$. The three equations involve only the edges of the triangle on these vertices. Thus, for each edge $f$ of that triangle,
\[
P_eP_fP_g=\tfrac12 P_eP_g.
\]
If $e,f,g$ are pairwise disjoint, multiply the displayed identity on the right by $P_e$ and compare with the adjoint after interchanging $f,g$ to obtain $\tfrac12P_eP_gP_e=P_eP_fP_gP_e=\tfrac12P_eP_fP_e$. The graph whose vertices are the edges of the remaining $K_5$, adjacent when disjoint, is the Petersen graph and is connected. Therefore $P_eP_fP_e$ is independent of the edge $f$ disjoint from $e$. Compressing a vertex equation at any vertex outside $e$ by $P_e$ leaves four equal terms. This proves \eqref{eq:angle}. Taking traces gives equal ranks for disjoint edges. Since the graph on the edges of $K_7$, with adjacency given by disjointness, is connected, all edge projections have equal rank. The vertex equations give the rank $d/6$.

Existence follows from the Kochen--Specker set with seven contexts \cite{KS,QPM}. We use the following explicit vectors. Label the vertices $\infty,0,1,\ldots,5$, write $e_0,\ldots,e_5$ for the standard basis of $\mathbb C^6$, and let $\omega$ be a primitive cube root of unity. For $i,j\in\{1,\ldots,5\}$, let $c_{ij}=1$ if $ij$ is an edge of the cycle $123451$, and let $c_{ij}=0$ otherwise. Define a function $s$ on the triples of $\{0,\ldots,5\}$ by
\[
s(\{0,i,j\})=c_{ij},\qquad s(\{i,j,k\})=-c_{lm},
\quad \{l,m\}=\{1,\ldots,5\}\setminus\{i,j,k\}
\]
(the second formula is for triples not containing 0). Assign the unit vectors
\[
v_{\infty i}=e_i,\qquad v_{ij}=\tfrac12\sum_{t\notin\{i,j\}}\omega^{s(\{i,j,t\})}e_t.
\]
Here $t\in\{0,\ldots,5\}$. Edges incident with $\infty$ give the standard basis, and $v_{\infty i}$ is orthogonal to $v_{ij}$. For distinct incident edges $ij,ik$ not incident with $\infty$, the phase differences $s(\{i,j,t\})-s(\{i,k,t\})$ on the three common coordinates, modulo three and in increasing order of $t$, are listed for representatives under the dihedral symmetries of the five-cycle and interchange of $j,k$:
\begin{center}
\begin{tabular}{cc@{\qquad}cc}
\toprule
$(i,j,k)$ & phases & $(i,j,k)$ & phases \\
\midrule
$(0,1,2)$ & $(2,0,1)$ & $(1,2,3)$ & $(1,0,2)$ \\
$(0,1,3)$ & $(0,2,1)$ & $(1,2,4)$ & $(1,2,0)$ \\
$(1,0,2)$ & $(1,0,2)$ & $(1,2,5)$ & $(0,2,1)$ \\
$(1,0,3)$ & $(2,0,1)$ & $(1,3,4)$ & $(0,2,1)$ \\
\bottomrule
\end{tabular}
\end{center}
In each case the three residues are $0,1,2$, so the inner product is zero. At each vertex the six incident unit vectors therefore form an orthonormal basis; the corresponding rank-one projections satisfy \eqref{eq:qpm}.
\end{proof}

Let $H_1=K_7-xy$ and $H_2=K_7-\{xy,zw\}$, where $x,y,z,w$ are distinct in $H_2$.
\begin{lemma}\label{lem:H1}
Consider a projective packing of $L(H_1)$ with $D_x=X$, $D_y=Y$ and $D_v=0$ for $v\in V(H_1)\setminus\{x,y\}$. Then $\Tr(X+Y)\ge d/3$. Equality implies $X=Y$ and $\rk X=d/6$. Conversely, any projection of rank $d/6$ can occur as $D_x=D_y$ in an equality case.
\end{lemma}
\begin{proof}
Let $S$ be the sum of edge projections in the induced $K_5$ on the vertices other than $x,y$. Subtracting the sum of the vertex identities at $x,y$ from the sum at the other five vertices gives $2S=3I+X+Y$. By Lemma~\ref{lem:cubic}, with $V=X+Y$,
\[
3d=\Tr(V^3+3V^2-V).
\]
The spectrum of $V$ lies in $[0,2]$. On this interval, $9t-(t^3+3t^2-t)=t(2-t)(t+5)\ge0$, with equality only at $0$ and $2$. Hence $\Tr V\ge d/3$. If equality holds, $V=2R$ for a projection $R$. Since $0\le X,Y\le I$ and $X+Y=2R$, both $X,Y$ equal $I$ on $\operatorname{ran}R$ and zero on $\ker R$. Thus $X=Y=R$. For the converse, take the direct sum of $d/6$ copies of the rank-one solution in Lemma~\ref{lem:K7}, conjugate by a common unitary to obtain the prescribed projection on $xy$, and delete $xy$.
\end{proof}

\begin{lemma}\label{lem:H2}
Consider a projective packing of $L(H_2)$ with $D_x=X$, $D_y=Y$, $D_z=Z$, $D_w=W$ and $D_v=0$ for $v\in V(H_2)\setminus\{x,y,z,w\}$. Then
\begin{equation}\label{eq:ineq}
3\Tr(X+Y+Z+W)-2d\ \ge\ \frac1{13}\Tr\big((X-Y)^2+(Z-W)^2\big).
\end{equation}
If $\Tr(X+Y+Z+W)=2d/3$, then $X=Y$, $Z=W$, each of $X,Y,Z,W$ has rank $d/6$, and $XZX=X/4$, $ZXZ=Z/4$. Conversely, any pair $X,Z$ of rank $d/6$ satisfying these two identities occurs in such an equality case.
\end{lemma}
\begin{proof}
Write $P,Q,A,B$ for the projections on $xz,xw,yz,yw$, respectively, and put
\[
\begin{aligned}
M&=X+Y,& N&=Z+W,& L&=X-Y,& J&=Z-W,\\
U&=P+Q+A+B,& F&=P+Q-A-B,\\
H&=P-Q+A-B,& G&=P-Q-A+B,\\
T&=2U+M+N-2I,& D_0&=L^2+J^2.
\end{aligned}
\]
In this calculation $G$ denotes a matrix rather than a graph. The three remaining vertices induce a triangle whose edge projections sum to a projection $B_0$. Subtracting the sum of the vertex identities at these three vertices from the sum at the four endpoints gives $T=2B_0-I$, so $T^2=I$. For the subgraph induced by deleting $x,y$ or $z,w$, the sum $S$ of its edge projections satisfies $2S=3I+M-N$ or $2S=3I+N-M$, respectively, by subtracting the sum of the identities at the deleted vertices from the sum at the retained vertices. Since each of these graphs has matching number two, Lemma~\ref{lem:cubic} gives
\[
\Tr\big[(3I\pm(M-N))((M-N)^2-I)\big]=0.
\]
Adding the two identities gives $\Tr[(M-N)^2]=d$. Put
\[
a=\Tr(M+N),\quad \delta=\Tr D_0,\quad
r_0=\Tr(L^2N+J^2M),\quad q=\ReTr(MUN).
\]
Then $d=2a-\delta-2\Tr(MN)$, since $M^2=2M-L^2$ and $N^2=2N-J^2$.

By orthogonality of projections on incident edges, $(T-N)X=(2(A+B)+Y-I)X$. Since $A,B,Y$ are pairwise orthogonal, $[2(A+B)+Y-I]^2=I-Y$. Taking the squared Hilbert--Schmidt norm and using the analogous equation with $X,Y$ interchanged gives $\Tr[M(T-N)^2]=\Tr L^2$. Interchanging the endpoint pairs yields $\Tr[N(T-M)^2]=\Tr J^2$. Adding the two trace equations and using $T^2=I$ yields
\[
\delta=a-4\ReTr(MTN)+\Tr(MN^2+NM^2).
\]
Since $T=2U+M+N-2I$ and $\Tr(MN^2+NM^2)=4\Tr(MN)-r_0$, we obtain
\begin{equation}\label{eq:reduced}
\delta=a-8q-4\Tr(MN)+3r_0,\qquad 3a-2d=\delta+3r_0-8q.
\end{equation}

It remains to prove
\begin{equation}\label{eq:certbound}
\delta+3r_0-8q\ge \delta/13.
\end{equation}
Appendix~\ref{app:cert} proves this inequality by an identity involving nonnegative quadratic forms. Substitution into \eqref{eq:reduced} gives \eqref{eq:ineq}.

If $a=2d/3$, then $\delta=0$, so $X=Y$ and $Z=W$. Restoring the two deleted edges and assigning them $X,Z$ gives a quantum perfect matching of $K_7$. Lemma~\ref{lem:K7} proves the rank and compression assertions.

Conversely, given such $X,Z$, take an orthonormal basis $u_1,\ldots,u_{d/6}$ of $\operatorname{ran}X$ and set $v_i=2Zu_i$. The compression identities show that the $v_i$ form an orthonormal basis of $\operatorname{ran}Z$ and that $\langle u_i,v_j\rangle=\delta_{ij}/2$. The Gram matrix of the combined bases determines the pair of subspaces up to a unitary transformation. By Lemma~\ref{lem:K7}, the direct sum of $d/6$ copies of the six-dimensional solution contains such a pair on the two disjoint edges. Conjugating all projections by such a unitary and deleting the two edges gives the required packing.
\end{proof}

The inequalities in Theorem~\ref{thm:odd}, together with the vertex constraints, do not characterize $\RV(G)$ for nonplanar graphs. For example, on $K_7-e$ assign weight $1/5$ to the edges incident with either endpoint of the deleted edge, and weight $3/20$ to every other edge. Each vertex has incident weight one. For an odd set of size $1$, $3$ or $5$, its internal weight is at most $\binom{|U|}{2}/5\le (|U|-1)/2$. For the whole graph, any planarizing edge set has at least five edges, since a simple planar graph on seven vertices has at most fifteen edges. Each such edge contributes at least $3/20$ to the right-hand side of \eqref{eq:odd}, and the total weight is $7/2$. Thus all the inequalities hold. However, projections realizing these weights would give a quantum perfect matching of $K_7-e$, contrary to Lemma~\ref{lem:H1}.

\section{Reduction from quantum 3-colorability}\label{sec:reduction}
Take disjoint copies of $H_1,H_2$ and an independent set of additional vertices. Join each endpoint of a deleted edge to exactly one of these vertices, so that each additional vertex has degree six. Add no other edges. The resulting graph is simple and $6$-regular.

\begin{lemma}\label{lem:assembly}
In any quantum perfect matching of such a graph, the restrictions to the copies of $H_1,H_2$ attain equality in Lemmas~\ref{lem:H1} and~\ref{lem:H2}, respectively. All edge projections have rank $d/6$. Conversely, rank-$d/6$ projections on the edges joining copies to additional vertices extend to a quantum perfect matching if they sum to $I$ at each additional vertex and satisfy the equality conditions at each copy.
\end{lemma}
\begin{proof}
The sum of the projection ranks on edges joining additional vertices to copies is $ad$, where $a$ is the number of additional vertices. If there are $k_1$ copies of $H_1$ and $k_2$ of $H_2$, then $6a=2k_1+4k_2$. The sum of the lower bounds in Lemmas~\ref{lem:H1} and~\ref{lem:H2} is $(k_1+2k_2)d/3=ad$. Hence equality holds in each copy. All projections on edges joining copies to additional vertices have rank $d/6$. Completing each packing to a quantum perfect matching of $K_7$ and applying Lemma~\ref{lem:K7} gives the same rank for all internal edge projections. For the converse, apply Lemmas~\ref{lem:H1} and~\ref{lem:H2} to extend the projections in each copy.
\end{proof}

By Lemma~\ref{lem:assembly}, the two edges joining a copy of $H_1$ to additional vertices have equal projections. In a copy of $H_2$ the projections likewise agree on the two edges at the endpoints of each deleted edge, and the resulting pair satisfies \eqref{eq:angle}. To join two copies in succession, add two vertices and five copies of $H_1$, each joined to both vertices. The five corresponding projections agree at the two vertices, so their remaining projections agree. Conversely, if both remaining projections equal a projection of rank $r=d/6$, decompose its orthogonal complement into five orthogonal rank-$r$ projections and apply Lemma~\ref{lem:assembly}.

Take a loopless auxiliary multigraph on designated vertices, with one projection per edge. For each pair of distinct auxiliary edges required to satisfy \eqref{eq:angle}, take a copy of $H_2$ and assign one deleted edge to each. For each auxiliary edge, order its two ends, its assigned copies and the endpoints of the assigned deleted edge in each copy. Replace the auxiliary edge as follows. If no copy of $H_2$ is assigned to it, join its ends by a copy of $H_1$. Otherwise join the two ends to the first endpoint in the first copy and the second endpoint in the last copy, respectively. Between successive copies use the construction of the preceding paragraph: join the two new vertices by five copies of $H_1$, and join them to the second endpoint in the earlier copy and the first endpoint in the later copy, respectively. All intermediate vertices and copies of $H_1$ are distinct; each copy of $H_2$ is shared by the two replacements to which it is assigned. Each replacement contributes one edge at each end of the auxiliary edge. If each designated vertex has degree six (including any other specified edges to copies), Lemma~\ref{lem:assembly} applies. For each auxiliary edge, all the projections along its replacement on edges joining copies to additional vertices agree, including those incident with its two designated vertices. Conversely, rank-$r$ projections on the auxiliary edges and other specified edges satisfying the vertex equations and compression identities extend to a quantum perfect matching.

\begin{definition}\label{def:context}
Let $\mathcal C$ be a finite family of six-element subsets (contexts) of a finite set of variables. The system is satisfiable if, for some positive integer $r$, there is an assignment of rank-$r$ projections in $M_{6r}(\mathbb C)$ to the variables such that the six projections in each context sum to $I$.
\end{definition}
Assume that every variable belongs to at least one context.

\begin{lemma}\label{lem:context}
Given a finite family of six-element contexts, one can construct a simple $6$-regular graph of the preceding form that has a quantum perfect matching if and only if the system is satisfiable. If the bipartite incidence graph between variables and contexts is connected, so is the constructed graph.
\end{lemma}
\begin{proof}
For each variable take two vertices $a,a'$ joined by six parallel auxiliary edges with projections $A_0,A_1,\ldots,A_5$. The vertex equations give $\sum_{i=0}^5 A_i=I$. Assign $A_0$ to the variable. For each occurrence of this variable in a context, introduce two new vertices $b,b'$ joined by five parallel auxiliary edges with corresponding projections $Q_1,\ldots,Q_5$. For every ordered pair $i,j\in\{1,\ldots,5\}$ with $i\ne j$, impose \eqref{eq:angle} on $Q_i,A_j$ by assigning a copy of $H_2$ to the corresponding auxiliary edges. This requires twenty copies per occurrence. One more edge is required at each of $b,b'$.

For each context take two vertices $h,h'$. For each of its six occurrences, join $b$ to $h$ through a new copy of $H_1$ and $b'$ to $h'$ through another. Replace the auxiliary edges as described above. Every designated vertex has degree six, and the graph depends only on the family of contexts, not on $r$.

Suppose the graph has a quantum perfect matching. By Lemma~\ref{lem:assembly} all projections represented by the auxiliary edges have rank $r=d/6$. The compression identities give, for each $i\in\{1,\ldots,5\}$,
\[
 Q_i\left(\sum_{j\ne i,\ 1\le j\le5} A_j\right)Q_i=\sum_{j\ne i,\ 1\le j\le5}\tfrac14 Q_i=Q_i.
\]
The sum in parentheses is a projection; its orthogonal complement is orthogonal to $Q_i$. In particular, $Q_iA_0=0$. Since the $Q_i$ are orthogonal and have total rank $5r$, they sum to $I-A_0$. The projections on the remaining edges at $b,b'$ are therefore $A_0$. Lemma~\ref{lem:H1} gives the same projections at $h,h'$. The equations at the vertices for the contexts show that the variable projections satisfy every context.

Conversely, suppose the context system has a solution. For any variable with projection $A_0$, take the direct sum of $r$ copies of the rank-one quantum perfect matching of $K_7$ and conjugate so that the projection on a chosen edge $xy$ equals $A_0$. Denote the other five vertices by $u_1,\ldots,u_5$. Assign the projections on $xu_i$ to $A_i$, and those on $yu_i$ to $Q_i$ for every occurrence of this variable. Each family sums to $I-A_0$. Whenever $i\ne j$, the edges $yu_i,xu_j$ are disjoint, so \eqref{eq:angle} holds by Lemma~\ref{lem:K7}. Thus the required compression identities and all equations at the additional vertices hold, with the remaining projections at the vertices for the occurrences and contexts given by the variable projections. Lemma~\ref{lem:assembly} and the construction extend these projections to a quantum perfect matching.

To prove connectedness, consider the bipartite incidence graph between variables and contexts. Each auxiliary-edge replacement is connected and contains both ends of that edge, since $H_1$ and $H_2$ are connected and successive copies are joined as described above. For each variable $X$, let $B_X$ be the union of the six replacements between its vertices $a,a'$. For each occurrence $o=(X,C)$, let $B_o$ be the union of the five replacements between its vertices $b,b'$ and the two connections through copies of $H_1$ to the vertices $h,h'$ of $C$, including their ends. Both $B_X$ and $B_o$ are connected. Moreover, $B_X$ and $B_o$ share a copy of $H_2$. For each context $C$, let $B_C$ be the union of the six subgraphs $B_o$ for its occurrences. As they all contain $h,h'$, the subgraph $B_C$ is connected. Thus the connected subgraphs $B_X,B_C$ cover the constructed graph and intersect whenever $X$ belongs to $C$. Connectedness of the incidence graph therefore implies connectedness of the constructed graph. The constructed graph is simple: the copies of $H_1,H_2$ are disjoint and simple, each endpoint of a deleted edge is joined to exactly one additional vertex, and no edges join additional vertices to each other.
\end{proof}

A finite-dimensional quantum $3$-coloring of a simple graph $F$ consists of projections $P_{v,i}$ in some $M_r(\mathbb C)$ such that $\sum_{i=1}^3 P_{v,i}=I_r$ at each vertex and $P_{u,i}P_{v,i}=0$ for every edge $uv$ and every color $i$. We use the undecidability of the existence of such a coloring \cite[Corollary 4.13]{Harris}.

\begin{lemma}\label{lem:colour}
Quantum $3$-colorability reduces effectively to the satisfiability of a finite family of six-element contexts. The graph constructed from this family in Lemma~\ref{lem:context} is connected and simple.
\end{lemma}
\begin{proof}
Let $F$ be a nonempty simple graph. Introduce three reference variables $R_1,R_2,R_3$ shared by all vertex contexts, and three color variables $P_{v,1},P_{v,2},P_{v,3}$ for every vertex $v$. For every $v$ put the three reference variables and the three color variables at $v$ into a context. For each edge $uv$ and each color $i$, form another context consisting of $P_{u,i},P_{v,i}$ and four new variables used only in this context.

In a solution, the reference projections are pairwise orthogonal, each of rank $r$. All color projections have range contained in the $3r$-dimensional range of $I-R_1-R_2-R_3$. In each vertex context the three color projections sum to the identity on this range. The edge contexts impose orthogonality of projections for the same color at adjacent vertices. Restriction to this common subspace gives a quantum $3$-coloring.

Conversely, take a quantum $3$-coloring on $\mathbb C^r$. Taking the direct sum of the three cyclic permutations of the colors gives a quantum $3$-coloring on $\mathbb C^{3r}$ in which each color projection has rank $r$. Adjoin an orthogonal $3r$-dimensional subspace and take the projections onto three mutually orthogonal $r$-dimensional subspaces of it as the reference projections. The complement of the two orthogonal rank-$r$ color projections in an edge context has dimension $4r$, so it is an orthogonal direct sum of four $r$-dimensional subspaces. Their projections give the four new variables in the edge context. This satisfies every context.

All vertex contexts are joined through the reference variable $R_1$, and each edge context shares a color variable with a vertex context. Every variable belongs to a context. Hence the incidence graph is connected, even if $F$ is disconnected. By Lemma~\ref{lem:context}, the constructed graph is connected and simple.
\end{proof}

Lemmas~\ref{lem:assembly}--\ref{lem:colour} prove undecidability on connected simple $6$-regular graphs and show that all edge projections in any quantum perfect matching of the constructed graph have equal rank. The order of the constructed graph is linear in $n+m$, where $n=|V(F)|$ and $m=|E(F)|$. There are $c=n+3m$ contexts, $s=3+3n+12m$ variables and $p=6c$ occurrences. There are $20p$ copies of $H_2$, each assigned to two auxiliary edges, and $5s+5p$ auxiliary edges with at least one assigned copy. Consequently there are $35p-5s$ pairs of successive copies in the orders assigned to the auxiliary edges. Hence the number of copies of $H_1$ is $5(35p-5s)+s+2p=177p-24s$ and the number of additional vertices is $2s+2p+2c+2(35p-5s)=72p-8s+2c$. The order of the resulting graph is $1451p-176s+2c=8180n+24012m-528$.

\section{The Gallai--Edmonds decomposition}\label{sec:GE}
\begin{lemma}\label{lem:GE}
For a graph constructed as in Lemma~\ref{lem:assembly}, the Gallai--Edmonds decomposition $(D,A,C)$ has $D$ equal to the union of the vertex sets of the copies of $H_1,H_2$, $A$ equal to the set of additional vertices and $C=\varnothing$.
\end{lemma}
\begin{proof}
Both $H_1$ and $H_2$ are factor-critical: deletion of any vertex gives $K_6$ with at most two edges removed. At least three factors of a $1$-factorization of $K_6$ avoid the deleted edges. Let $a$ be the number of additional vertices and $k$ the number of copies. In the bipartite graph with additional vertices on one side and copies on the other, an additional vertex is adjacent to a copy if an edge joins them in the constructed graph. The $6|S|$ edges leaving any nonempty set $S$ of additional vertices meet at least $6|S|/4$ copies, since each copy has at most four such edges. In particular $|N(S)|\ge |S|+1$. Thus, after deleting any specified copy from the bipartite graph, Hall's theorem gives a matching saturating the additional vertices. Choose the corresponding edges of the constructed graph and use factor-criticality inside the copies to obtain a matching leaving exactly $k-a$ vertices unmatched, one in each copy not matched to an additional vertex. Any vertex of the specified copy may be left unmatched.

A matching covering exactly $b$ additional vertices meets at most $b$ copies in edges to additional vertices. Each of the other copies has odd order and contains an unmatched vertex; $a-b$ additional vertices are also unmatched. Thus at least $k+a-2b\ge k-a$ vertices are unmatched. It follows that every maximum matching covers all additional vertices and each vertex of each copy is unmatched by some maximum matching. This proves the asserted decomposition.
\end{proof}

We now restrict the components of $G[D]$ to copies of $H_1$.
\begin{lemma}\label{lem:replace}
Let $F$ be a connected simple $6$-regular graph. Form $\widehat F$ by deleting each edge $uv$, adding a disjoint copy of $K_7-xy$, and adding the edges $ux,vy$. Then $\widehat F$ is a connected simple $6$-regular graph and satisfies $\qpm(\widehat F)$ if and only if $F$ has a quantum perfect matching with all edge projections of equal rank. In the Gallai--Edmonds decomposition of $\widehat F$, $D$ is the union of the vertex sets of the inserted copies, $A=V(F)$, and $C=\varnothing$.
\end{lemma}
\begin{proof}
The original vertices form an independent set of vertices of degree six. The two endpoints of the deleted edge in each copy now have degree six, as do the other five vertices. Connectedness and simplicity follow directly from the replacement. By Lemma~\ref{lem:assembly}, every quantum perfect matching has edge projections of rank $d/6$, and each inserted copy has equal projections on the two edges to additional vertices. Assigning that projection to the original edge gives the required solution of $F$. Conversely, in a quantum perfect matching of $F$ with equal ranks, every edge projection has rank $d/6$ by the vertex equation, and Lemma~\ref{lem:H1} extends the solution independently to every inserted copy. Lemma~\ref{lem:GE} proves the decomposition.
\end{proof}

Apply Lemma~\ref{lem:replace} to the output of Lemma~\ref{lem:colour}, whose quantum perfect matchings have equal-rank projections. The input graph has a quantum $3$-coloring if and only if $\qpm(\widehat F)$. This proves part (1) of Theorem~\ref{thm:main}. The order increases by a factor of 22, since a $6$-regular graph of order $N$ has $3N$ edges and each inserted copy has seven vertices. The decomposition holds whether or not $\widehat F$ has a quantum perfect matching.

\section{Cubic graphs}\label{sec:cubic}
Two constructions reduce the maximum degree to three, independently of the dimension.

\begin{lemma}\label{lem:split}
For every connected simple $6$-regular graph $G$, there is a connected simple graph $G_0$ of maximum degree at most three such that $\qpm(G)$ if and only if $\qpm(G_0)$.
\end{lemma}
\begin{proof}
Replace each vertex by a path on eleven vertices, with consecutive vertices denoted by $L_1,R_1,L_2,R_2,\ldots,R_5,L_6$. Join each of the six original incident edges to a different vertex $L_i$. The new graph is simple, connected and has maximum degree three. Given a solution on the new graph, subtract the sum of vertex equations at $R_1,\ldots,R_5$ from the sum at $L_1,\ldots,L_6$ in each path. The path edges cancel, and the projections on the six original incident edges sum to $I$. Conversely, suppose the six original incident projections are $P_1,\ldots,P_6$, in this order. For $1\le i\le5$ assign
\[
P_{L_iR_i}=I-\sum_{j=1}^iP_j,\qquad
P_{R_iL_{i+1}}=\sum_{j=1}^iP_j.
\]
These are projections, since the $P_j$ are orthogonal, and all vertex equations hold. This extends the quantum perfect matching to $G_0$.
\end{proof}

\begin{lemma}\label{lem:regular}
Let $G_0$ be a connected simple graph with maximum degree at most three and at least one vertex of degree less than three. There is a connected simple cubic graph $G_1$ such that $\qpm(G_0)$ if and only if $\qpm(G_1)$.
\end{lemma}
\begin{proof}
Let $B$ be the graph obtained by subdividing one edge of $K_4$ once, with subdivision vertex $w$. Suppose a copy of $B$ is joined to a new vertex $z$ by an edge $wz$, the only edge joining $B$ to the rest of the graph. In a quantum perfect matching, denote its projection by $P$. The graph $B$ is planar and has odd order, and its only boundary edge is $wz$. By the planar odd-cut inequality \eqref{eq:cut}, $\rk P\ge d$, so $P=I$. Hence all other projections on edges incident with $z$ are zero. Conversely, the assignment extends to $B$ by assigning $I$ to the two edges of a perfect matching of $B-w=K_4-e$ and zero to the other edges of $B$.

Take two disjoint copies of $G_0$. For each vertex $v$ of $G_0$ add $3-d_{G_0}(v)$ disjoint copies of the six-vertex graph consisting of $B$ and $z$ joined by $wz$. Join each corresponding $z$ to the copies of $v$ in the two copies of $G_0$. All vertices now have degree three. There are no multiple edges or loops, and the new graph is connected because the copies of $G_0$ are connected and at least one $z$ is adjacent to both copies. Every edge joining a new vertex to an original vertex has projection zero. Therefore a quantum perfect matching restricts to one on each copy of $G_0$. Conversely, use a quantum perfect matching on each copy of $G_0$ and the specified projections on the new edges.
\end{proof}

The graph in Lemma~\ref{lem:split} has vertices of degree two, so Lemma~\ref{lem:regular} applies. This proves part (2) of Theorem~\ref{thm:main}. For a $6$-regular input graph of order $N$, $G_0$ has $11N$ vertices and $\sum_{v\in V(G_0)}(3-d_{G_0}(v))=7N$, since each path has seven vertices of degree two. The cubic output has $2\cdot11N+6\cdot7N=64N$ vertices.

Finally, if $\Delta(G)\le2$, each component is a path (possibly a single vertex) or a cycle. At an end vertex of a nontrivial path the edge projection must be $I$; hence along the path projections alternate $I,0$. An odd-order path cannot have a quantum perfect matching; neither can an isolated vertex. On a cycle projections alternate $P,I-P$, so an odd cycle would force $P=I/2$, which is not a projection. Each remaining component has a perfect matching. This proves the final assertion of Theorem~\ref{thm:main}.

\section{Sharp connectivity and density thresholds}\label{sec:threshold}

Replacing an edge by a path of odd length preserves the existence of a quantum perfect matching in each dimension: the degree-two vertex equations make the projections along the path alternate between $P$ and $I-P$, and the projections on the first and last edges agree.

\begin{proposition}\label{prop:cycle}
For every connected simple cubic graph $F$ of order $N$, one can effectively construct a simple even-order $2$-connected subcubic graph $H$ of order $10N$ such that $\qpm(H)$ if and only if $\qpm(F)$. The vertices of degree two in $H$ all lie on one induced even cycle and are independent. Suppressing them yields a simple $3$-connected cubic graph.
\end{proposition}
\begin{proof}
Replace each edge of $F$ by a three-edge path to obtain $F_0$. Its $3N$ new vertices have degree two, and its original vertices have degree three. Put $s=3N$, enumerate the degree-two vertices $u_1,\ldots,u_s$, add an even cycle
\[
 a_1b_1a_2b_2\cdots a_sb_sa_1,
\]
and join $u_i$ to $a_i$ for each $i$. The resulting graph $H$ has $4N+2s=10N$ vertices. It is simple and has degree three except at the $b_i$.

Subtracting the sum of the vertex equations on the $b_i$ from that on the $a_i$ gives $\sum_i P_{u_ia_i}=0$. All these projections vanish by positivity. Conversely a quantum perfect matching of $F_0$ extends by using a perfect matching of the added cycle and zero on the connecting edges. The equivalence follows by the observation on subdivision.

Suppress the $b_i$, obtaining a cubic graph $B$ consisting of $F_0$, the cycle on the $a_i$, and the joining edges. We prove that deleting any set of at most two vertices leaves $B$ connected. If both deleted vertices lie on the added cycle, $F_0$ remains intact and every remaining cycle vertex has a neighbor there. If both lie in $F_0$, the cycle remains intact and every surviving subdivision vertex has a neighbor on it; every surviving original vertex of $F$ has three distinct subdivision neighbors, at least one of which survives. If one deleted vertex lies in each part, the remaining cycle is connected. All surviving subdivision vertices except possibly the unique vertex whose cycle neighbor was deleted are adjacent to the cycle. Each surviving original vertex has at least one surviving subdivision neighbor adjacent to the remaining cycle, and the exceptional subdivision vertex, if present, has a surviving neighbor in $F_0$ that is connected to the cycle: its two neighbors are one original vertex and another subdivision vertex. This also covers deletion of fewer than two vertices. Thus $B$ is $3$-connected. Subdividing edges of a $2$-connected graph preserves $2$-connectedness, so $H$ has the asserted properties.
\end{proof}

\begin{lemma}\label{lem:sparse}
For any nonempty subcubic graph $H$ and positive odd integer $\ell$, let $H^{(\ell)}$ be obtained by replacing every edge with a path of length $\ell$. Then
\[
 \mad(H^{(\ell)})\le 2+\frac{2}{3\ell-1}.
\]
If $H$ has a cycle, its girth is multiplied by $\ell$.
\end{lemma}
\begin{proof}
If a subgraph of $H^{(\ell)}$ has average degree greater than two, repeatedly delete vertices of degree at most one. A nonempty subgraph of minimum degree at least two remains, with average degree no smaller than before. Such a subgraph contains complete subdivided paths or none of their edges, so it is obtained by replacing each edge by a path of length $\ell$ in a subgraph $J$ of $H$. Write $v=|V(J)|$, $e=|E(J)|$. Since $2e\le3v$, its average degree is at most
\[
 \frac{2\ell e}{v+(\ell-1)e}\le\frac{6\ell}{3\ell-1}.
\]
Every cycle is obtained from a cycle in $H$ by the same subdivision.
\end{proof}

For higher connectivity we replace the cycle by a regular bipartite graph.

\begin{lemma}\label{lem:core}
Let $k\ge2$, $m\ge k$, and let $B_{k,m}$ be the bipartite graph with parts $\{a_i:i\in\mathbb Z_m\}$ and $\{b_i:i\in\mathbb Z_m\}$, where $a_i$ is adjacent to $b_{i+j}$ for $0\le j<k$. Then $B_{k,m}$ is simple, $k$-regular and $k$-connected, and it has a perfect matching.
\end{lemma}
\begin{proof}
Simplicity, regularity and the matching $\{a_ib_i:i\in\mathbb Z_m\}$ follow from the construction. For any nonempty set $U$ on either side, the cyclic interval of shifts gives
\[
 |N(U)|\ge\min\{m,|U|+k-1\}.
\]
Indeed, successively adding the next cyclic shift increases the union by at least one until the union is the entire cyclic group: if a nonempty union of consecutive shifts does not increase at the next step it is invariant under translation by one.

Suppose a set of $x$ vertices on the first side and $y$ on the second, with $x+y<k$, disconnects the graph. Every surviving vertex has a surviving neighbor, so any component and its complement in the remaining graph both meet both sides. Let $U,W$ be the two parts of one component. The neighborhood estimates and the existence of surviving vertices on both sides outside this component imply
\[
 |W|+y\ge|U|+k-1,\qquad |U|+x\ge|W|+k-1.
\]
Adding the inequalities contradicts $x+y<k$. Hence $B_{k,m}$ is $k$-connected.
\end{proof}

\begin{proof}[Proof of Theorem~\ref{thm:threshold}]
First, every even-order $k$-connected graph with $\Delta(G)\le k$ is $k$-regular and $k$-edge-connected. For any nonempty $S\subseteq V(G)$, each odd component of $G-S$ has a cut of at least $k$ edges to $S$. Since the sum of the degrees on $S$ is $k|S|$, Tutte's condition holds. It also holds for $S=\varnothing$, by connectedness and even order. Tutte's theorem gives a perfect matching. If $\mad(G)\le k$, the degree lower bound $\delta(G)\ge k$ and the average-degree bound force $k$-regularity, so the same argument applies.

For $k=2$, Proposition~\ref{prop:cycle} and Theorem~\ref{thm:main} show undecidability on even-order $2$-connected subcubic graphs. Choose a sufficiently large fixed odd $\ell$ in Lemma~\ref{lem:sparse}. Odd-length subdivision preserves even order, $2$-connectedness, and the existence of a quantum perfect matching; the lemma gives the required density and any fixed girth bound. The graph has vertices of degrees two and three, hence $\kappa(G)=2$ and $\Delta(G)=3$.

Now let $k\ge3$. Start with a connected simple cubic input $F$ and the graph $F_0$ obtained by replacing each edge by a three-edge path, as in Proposition~\ref{prop:cycle}. For $v\in V(F_0)$ let
\[
 q(v)=k-d_{F_0}(v),\qquad t=\sum_{v\in V(F_0)}q(v).
\]
Choose an integer $D\ge1$ with $1/(2D-1)\le\varepsilon$, and $m\ge\max\{k,tD\}$. Attach $q(v)$ edges from each vertex $v$ to distinct vertices on the $a$-side of $B_{k,m}$, using exactly the $t$ designated vertices $a_{jD}$, $0\le j<t$, once each. Denote the resulting graph by $G$. It is simple and even-order. All its vertices have degree $k$, except the designated vertices, which have degree $k+1$. The sum of the $a$-side vertex equations minus that of the $b$-side gives zero as the sum of the projections on all joining edges. Positivity forces each to be zero. Conversely, use the perfect matching of $B_{k,m}$ and zero joining projections to extend a quantum perfect matching of $F_0$. Thus $\qpm(G)$ if and only if $\qpm(F)$.

We verify $k$-connectedness. The subgraph $B_{k,m}$ remains connected after deletion of fewer than $k$ vertices. Every nonempty set $C\subseteq V(F_0)$ satisfies
\begin{equation}\label{eq:externalneigh}
 \sum_{v\in C}(3-d_{F_0}(v))+|N_{F_0}(C)\setminus C|\ge3.
\end{equation}
If $C$ contains an original vertex, each of its three distinct subdivision neighbors contributes either one to the first sum (if it lies in $C$) or one to the external neighborhood. Otherwise $C$ consists entirely of subdivision vertices. For one vertex the first sum is one and there are two distinct neighbors; for two vertices the first sum is two and there is at least one external neighbor, by connectedness; for at least three vertices the first sum suffices. Hence
\[
 \sum_{v\in C}q(v)+|N_{F_0}(C)\setminus C|\ge3+(k-3)|C|\ge k.
\]
If a surviving component $C$ of the portion in $F_0$ had no edge to the surviving part of $B_{k,m}$, the deleted set would contain all the distinct designated attachment vertices for $C$ and every vertex of its external neighborhood in $F_0$. By the inequality, at least $k$ vertices would have been deleted. This contradiction proves $k$-connectedness. Since $F_0$ contains subdivision vertices of degree two, $t>0$. Thus $\Delta(G)=k+1$, and the $b$-side vertices of degree $k$ imply $\kappa(G)=k$.

Finally, for every designated vertex $a_{jD}$ take the path of $2D-1$ vertices
\[
 a_{jD},b_{jD+1},a_{jD+1},\ldots,b_{jD+D-1},a_{jD+D-1}.
\]
These paths are pairwise vertex-disjoint and lie in $B_{k,m}$. For a nonempty set $S\subseteq V(G)$, if such a path starts in $S$ and does not lie entirely in $S$, its first edge leaving $S$ is a distinct cut edge of $S$. The paths that start in $S$ and stay in $S$ contain $2D-1$ vertices each. Writing $A_*$ for the set of designated attachment vertices gives
\[
 |A_*\cap S|-|\delta(S)|\le\frac{|S|}{2D-1}.
\]
Since $2|E(S)|=k|S|+|A_*\cap S|-|\delta(S)|$, this yields $\mad(G)\le k+1/(2D-1)\le k+\varepsilon$. The construction is effective for fixed $k,\varepsilon$. Applying the undecidable cubic input problem proves the theorem.
\end{proof}

\begin{corollary}\label{cor:degeneracy}
The existence of a quantum perfect matching is undecidable on $2$-degenerate graphs of arboricity at most two. On pseudoforests, a quantum perfect matching exists if and only if a perfect matching exists, in particular on all graphs of maximum average degree at most two.
\end{corollary}
\begin{proof}
A connected subcubic graph with at least one degree-two vertex is $2$-degenerate: a subgraph of minimum degree three would contain every neighbor of each of its vertices and hence be the whole connected graph, a contradiction. A $2$-degenerate graph has arboricity at most two: order the vertices so that each vertex has at most two later neighbors, assign these later edges to different classes and orient each towards the later vertex. Each class contains no undirected cycle, since the least vertex of such a cycle would have two outgoing edges of that class. Proposition~\ref{prop:cycle} proves the first assertion.

If $\mad(G)\le2$, each component has at most one cycle, since it has at most as many edges as vertices. In a graph of this form, a leaf $v$ with neighbor $u$ forces $P_{uv}=I$ and all other edges incident to $u$ to be zero. The existence of a quantum perfect matching is therefore equivalent to that of $G-\{u,v\}$, with the same extension in the reverse direction. Repeat until only paths, isolated vertices or cycles remain, and apply Theorem~\ref{thm:main}. Alternatively, this follows from Corollary~\ref{cor:surface}, since pseudoforests are planar.
\end{proof}

\section{Consequences}\label{sec:conseq}
For fixed $d\ge1$, the existence of projections satisfying \eqref{eq:qpm} is decidable by quantifier elimination over real closed fields~\cite{BPR}: use the real and imaginary parts of the matrix entries as variables and impose $P_e=P_e^*$, $P_e^2=P_e$ and \eqref{eq:qpm}.

\begin{corollary}\label{cor:dimension}
There is no computable function $f\colon\mathbb N\to\mathbb N$ such that every graph $G$ satisfying $\qpm(G)$ admits a solution of dimension at most $f(|V(G)|)$. This holds on each of the undecidable graph classes in Theorems~\ref{thm:main} and~\ref{thm:threshold}.
\end{corollary}
\begin{proof}
Given such a function for one class, testing for a solution for $1\le d\le f(|V(G)|)$ would decide $\qpm(G)$ on that class, contradicting the corresponding undecidability theorem.
\end{proof}

For each fixed order, there are only finitely many graphs up to isomorphism, so a finite upper bound exists for that order. Corollary~\ref{cor:dimension} rules out a computable bound as a function of the order. Enumerating dimensions and testing for a solution in each dimension shows that $\qpm$ is recursively enumerable.

\begin{corollary}\label{cor:RE}
The problem of deciding $\qpm(G)$ is complete for the recursively enumerable sets under computable many-one reductions on each of the two graph classes in Theorem~\ref{thm:main}.
\end{corollary}
\begin{proof}
Bowen, Chapman and Vidick \cite[Theorem 2.31 and Definition 2.18]{BCV} give an effective reduction from the halting problem to finite tailored games: in the halting case the game has a finite-dimensional perfect $Z$-aligned permutation strategy commuting along edges, whereas in the nonhalting case its synchronous quantum value is less than $1/2$. We use only that the perfect strategy is synchronous and is represented by finite-dimensional projection-valued measurements. The finite verifier can be computed from the description of the game. Embed each question's answer set in a common finite answer set with at least three labels. On diagonal question pairs require equal legal answers; on off-diagonal pairs tested by the original verifier retain its acceptance conditions with illegal labels prohibited; allow legal answers on the remaining pairs. On a diagonal pair tested by the original verifier impose both conditions. Assign positive probability to every question pair. A perfect finite-dimensional synchronous strategy exists for one game if and only if it exists for the other: for perfect success, every forbidden answer pair at a tested question pair has probability zero. On a diagonal pair the added legality constraints force every projection for an added illegal answer to be zero. Harris \cite[Corollary 4.7]{Harris} reduces the existence of a perfect finite-dimensional synchronous strategy to quantum $3$-colorability. Composing these reductions with those of Sections~\ref{sec:reduction}--\ref{sec:cubic} gives a reduction from the halting problem on each graph class. Together with recursive enumerability, this proves completeness.
\end{proof}

\begin{corollary}\label{cor:line}
The quantum independence number is not computable on connected $4$-regular line graphs. More precisely, deciding whether $\alpha_q(H)=|V(H)|/3$ is undecidable even when $H$ is the line graph of a connected simple cubic graph.
\end{corollary}
\begin{proof}
Let $G_0$ be any graph obtained by applying Lemma~\ref{lem:split} to the output of Lemma~\ref{lem:colour}. Construct the connected cubic graph $K$ from $G_0$ as in Lemma~\ref{lem:regular}. Set $n_0=|V(G_0)|$ and $k=\sum_{v\in V(G_0)}(3-d_{G_0}(v))$, so $|V(K)|=2n_0+6k$. In each of the $k$ new six-vertex subgraphs of $K$, choose $zw$ and the two edges of a perfect matching of $B-w$. These $3k$ edges are pairwise disjoint and meet no vertex of either copy of $G_0$. Together with the edges of those copies, they induce $2L(G_0)\sqcup3kK_1$ in $L(K)$, where $2L(G_0)$ denotes the disjoint union of two copies of $L(G_0)$.

Let $(P_{i,e})$ be a quantum $t$-independent set in $L(K)$ in dimension $d$. For each $e\in E(K)$ put $P_e=\sum_{i=1}^t P_{i,e}$. The summands are orthogonal, and $P_eP_f=0$ for distinct incident edges $e,f$: terms with the same label vanish because the projections for that label sum to $I$, and those with different labels vanish by adjacency in $L(K)$. Thus $\sum_e\Tr P_e=td$ and
\[
  2td=\sum_{v\in V(K)}\Tr\Big(\sum_{e\ni v}P_e\Big)\le |V(K)|d .
\]
Equality implies that every projection $\sum_{e\ni v}P_e$ has rank $d$ and is therefore $I$. Hence $\alpha_q(L(K))\le |V(K)|/2$, and equality implies $\qpm(K)$.

Suppose $\qpm(G_0)$ holds, with projections $(\widetilde{P}_e)_{e\in E(G_0)}$. Orient the edges of $G_0$ arbitrarily and use one label for each vertex $v\in V(G_0)$ on $2L(G_0)$. For an edge $e$ incident with $v$, assign $\widetilde{P}_e$ to the vertex corresponding to $e$ in the first copy of $L(G_0)$ if $e$ is directed out of $v$, and in the second copy otherwise. Assign zero to all other vertices for that label. The projections for each label sum to $I$. Distinct labels cannot have nonzero projections at the same vertex, because the two labels corresponding to the endpoints of an edge use different copies. Projections assigned to adjacent vertices of the same copy are orthogonal because the corresponding edges of $G_0$ are incident. This gives a quantum $n_0$-independent set on $2L(G_0)$. Extend it to $L(K)$ by assigning a new label to each of the $3k$ selected vertices, with projection $I$ at that vertex and zero elsewhere, and extending the original labels by zero. Consequently $\alpha_q(L(K))\ge n_0+3k=|V(K)|/2$, and the reverse inequality was proved above.

Conversely, if $\alpha_q(L(K))=|V(K)|/2$, the equality argument gives $\qpm(K)$, which implies $\qpm(G_0)$ by Lemma~\ref{lem:regular}. Since $K$ is connected, simple and cubic, $L(K)$ is connected and $4$-regular, and $|V(L(K))|=3|V(K)|/2$. The construction is effective and $\qpm(G_0)$ holds if and only if $\alpha_q(L(K))=|V(L(K))|/3$.
\end{proof}

\section*{Concluding remarks}
Undecidability rules out any general characterization with an effective decision procedure. There can be no computably enumerable family of verifiable finite certificates for all graphs without a quantum perfect matching either, by Corollary~\ref{cor:RE}.

The structural results leave open the decision problem on odd-order toroidal graphs and, equivalently, on even-order graphs of orientable genus at most two. Theorem~\ref{thm:saturation} reduces these problems to factor-critical graphs of genus one. It remains to find a direct geometric proof of the trace inequality in Lemma~\ref{lem:H2}. The results do not address limiting or commuting operator strategies.

\appendix
\section{Verification of the trace identity}\label{app:cert}
We use the notation of Lemma~\ref{lem:H2} to prove \eqref{eq:certbound}. The calculation uses idempotence, orthogonality for incident edges, cyclicity of trace and invariance of the real part of the trace under adjoints.

Write $\norm V^2=\Tr(V^*V)$. For a real symmetric matrix $K$, let
\[
\mathcal Q_K(v_1,\ldots,v_k)=\sum_{i,j}K_{ij}\ReTr(v_i^*v_j).
\]
Use the matrices
\[
C_0=\begin{pmatrix}125&31\\31&8\end{pmatrix},\qquad
K_0=\begin{pmatrix}34&44&-12\\44&60&-8\\-12&-8&44\end{pmatrix}.
\]
Their leading principal minors are $(125,39)$ and $(34,104,2208)$, respectively, so both matrices are positive definite. Set
\begin{align*}
\mathcal V&=\mathcal Q_{C_0}(LJ,LH+FJ),\\
\mathcal S&=\mathcal Q_{K_0}\big(L(M-I-2N),\,
 L(U-I)+\tfrac32 LN,\,GJ-2LN\big).
\end{align*}
Let $\mathcal S'$ be obtained from $\mathcal S$ by interchanging $x,z$ and $y,w$ (so $Q,A$ are interchanged). We claim that
\begin{equation}\label{eq:tracecert}
\begin{aligned}
78(\delta+3r_0-8q)={}&6\delta+12\norm{L^2-J^2}^2
 +2\mathcal V+\mathcal S+\mathcal S'\\
 &-22\Tr[D_0(T^2-I)].
\end{aligned}
\end{equation}
Each quadratic form is nonnegative by positive definiteness of its coefficient matrix and the Hilbert--Schmidt inner product. Since $T^2=I$, \eqref{eq:tracecert} gives $78(\delta+3r_0-8q)\ge6\delta$, proving \eqref{eq:certbound}.

For the expansion, denote $X,Y,Z,W$ by $x,y,z,w$ and $P,Q,A,B$ by $p,q,a,b$ (in a word, $q$ is a letter, not the scalar in \eqref{eq:tracecert}). Each word represents the real part of the trace of a product of at most four projections. Associate to $x,y,z,w$ the singleton vertex sets and to $p,q,a,b$ the endpoint sets of $xz,xw,yz,yw$, respectively. The product of projections denoted by distinct letters with intersecting vertex sets is zero. Cyclic rotations and reversal preserve the real part of the trace. Consecutive equal letters reduce to one letter, including at the ends of a cyclic word.

Collect terms under the group of eight permutations generated by interchanging $x,y$, interchanging $z,w$, and interchanging the two pairs. Interchanging $x,y$ negates $L,F,G$ and fixes $M,N,J,U,H$; interchanging $z,w$ negates $J,H,G$ and fixes $M,N,L,U,F$. In each of $\mathcal V,\mathcal S$ the arguments are either all negated or all unchanged. Interchanging the pairs exchanges $\mathcal S$ and $\mathcal S'$, and replaces each argument of $\mathcal V$ by its adjoint. Since $C_0$ is real symmetric, this leaves $\mathcal V$ unchanged by cyclicity and invariance of the real part of the trace under adjoints. The other terms are invariant under these substitutions. Hence every column below is invariant, and grouping over the eight permutations imposes no symmetry assumption on the projections.

For each orbit the table gives the sum of its coefficients divided by eight. The final column gives the contribution of $-22\Tr[D_0(T^2-I)]$. The representative of each orbit is the lexicographically least reduced word under cyclic rotation, reversal and the endpoint permutations. Unlisted coefficients are zero. Since each column is invariant, comparing orbit sums suffices. In every row the first coefficient equals the sum of the others. This proves \eqref{eq:tracecert} without any assumption of linear independence of the words.

\begin{center}
\small
\begin{tabular}{lrrrrrr}
\toprule
word & left & $6\delta$ & $12\norm{L^2-J^2}^2$ & $2\mathcal V$ & $\mathcal S+\mathcal S'$ & last\\
\midrule
$w$ & 39 & 3 & 6 & 0 & 30 & 0\\
$aw$ & 0 & 0 & 0 & 16 & -16 & 0\\
$wx$ & 234 & 0 & -12 & 125 & 99 & 22\\
$wz$ & -39 & -3 & -12 & 0 & -13 & -11\\
$awx$ & -312 & 0 & 0 & -124 & -100 & -88\\
$wxy$ & -234 & 0 & 24 & -250 & 80 & -88\\
$aqyx$ & 0 & 0 & 0 & 16 & -104 & 88\\
$awax$ & 0 & 0 & 0 & 16 & -16 & 0\\
$awyx$ & 0 & 0 & 0 & 124 & -212 & 88\\
$awzw$ & 0 & 0 & 0 & 0 & -88 & 88\\
$wxwz$ & 0 & 0 & 0 & 0 & -44 & 44\\
$wxyz$ & 0 & 0 & -12 & 125 & -135 & 22\\
$wzwz$ & 0 & 0 & 6 & 0 & -17 & 11\\
\bottomrule
\end{tabular}
\end{center}
For example, $\delta=\Tr(x+y-2xy+z+w-2zw)$ gives coefficients $3$ and $-3$ on $w$ and $wz$ in the $6\delta$ column after grouping and division by eight. The other entries follow by substituting the expressions for $L,J,M,N,U,F,H,G,T$ and applying the same reductions. The reductions and coefficient sums verify the identity by rational arithmetic. The supplementary Python 3 file \texttt{QPM\_Four\_Endpoint\_Verifier.py} (Online Resource 1) expands the free noncommutative polynomials and compares the coefficients of the reduced trace words without using the endpoint permutations. It also checks the leading principal minors, the endpoint symmetries and all entries in the orbit table. The program uses exact rational arithmetic and requires only the Python standard library.

\section*{Statements and Declarations}
\textbf{Funding.} This work was supported by the National Natural Science Foundation of China (Grant No. 12171088).\par
\textbf{Competing interests.} The author declares no competing interests.\par
\textbf{Author contributions.} Ailian Chen is the sole author and takes responsibility for the work.\par
\textbf{Data and code availability.} No datasets were generated. Appendix~\ref{app:cert} contains the exact trace identity and its verification. Online Resource 1 (\texttt{ESM\_1.zip}) contains the standalone exact-arithmetic verification program.\par
\textbf{AI-assisted research and manuscript preparation.} ChatGPT was used in proof exploration, internal checking, verification code development and manuscript editing. The author independently verified the mathematical claims and code, approved the final manuscript and takes responsibility for its contents.

\end{document}